\documentclass[conference,a4paper]{IEEEtran}
\IEEEoverridecommandlockouts
\usepackage{cite}
\usepackage{amsmath,amssymb,amsfonts}
\usepackage{algorithmic}
\usepackage{graphicx}
\usepackage{tikz}
\usetikzlibrary{arrows.meta}
\usepackage{textcomp}
\usepackage{xcolor}
\usepackage{orcidlink}  
\usepackage[acronym]{glossaries}
\usepackage[inline]{enumitem}
\usepackage{tabularx,booktabs}
\usepackage[capitalise]{cleveref}
\usepackage{multirow}
\usepackage{siunitx}
\hypersetup{hidelinks}
\newacronym{mcu}{MCU}{Microcontroller Unit}
\newacronym{sota}{SoTa}{State-of-the-Art}
\newacronym{rvt}{RVT}{Recurrent Vision Transformer}
\newacronym{sast}{SAST}{Scene Adaptive Sparse Transformers}
\newacronym{cl}{CL}{Continual Learning}
\newacronym{od}{OD}{On-Device}
\newacronym{npu}{NPU}{Neural Processing Unit}
\newacronym{iot}{IoT}{Internet-of-Things}
\newacronym{sram}{SRAM}{Static Random-Access Memory}
\newacronym{dtcm}{DTCM}{Data Tightly Coupled Memory}
\newacronym{sdram}{SDRAM}{Synchronous Dynamic Random-Access Memory}
\newacronym{cpu}{CPU}{Central Processing Unit}
\newacronym{mac}{MAC}{Multiply-Accumulate Operation}
\newacronym{rgb}{RGB}{Red, Green, Blue}
\newacronym{ospi}{OSPI}{Octal Serial Peripheral Interface}
\newacronym{lstm}{LSTM}{Long Short-Term Memory}
\newacronym{pafpn}{PAFPN}{Path Aggregation Feature Pyramid Network}
\newacronym{pp}{PP}{Percentage Points}
\newacronym{abr}{ABR}{Augmented Box Replay}

\def\BibTeX{{\rm B\kern-.05em{\sc i\kern-.025em b}\kern-.08em
    T\kern-.1667em\lower.7ex\hbox{E}\kern-.125emX}}

\usepackage{eso-pic}
\usepackage{url}
\AddToShipoutPictureBG*{
  \AtPageUpperLeft{%
    \put(0,-40){\raisebox{15pt}{\makebox[\paperwidth]{\begin{minipage}{21cm}\centering
      \textcolor{gray}{This paper has been accepted for publication at \\ IEEE SAS 2027, Ho Chi Minh City, Vietnam.}
    \end{minipage}}}}%
  }
  \AtPageLowerLeft{%
    \raisebox{20pt}{\makebox[\paperwidth]{\begin{minipage}{19cm}\centering
      \textcolor{gray}{ \copyright 2027 IEEE.  Personal use of this material is permitted.  Permission from IEEE must be obtained for all other uses, in any current or future media, including reprinting/republishing this material for advertising or promotional purposes, creating new collective works, for resale or redistribution to servers or lists, or reuse of any copyrighted component of this work in other works.
      }
    \end{minipage}}}%
  }
}

\begin{document}
\bstctlcite{IEEEexample:BSTcontrol}
\title{{\huge Learning from Events: Class-Incremental Object Detection on NPU-Enabled Microcontrollers}\\
}

\author{
\IEEEauthorblockN{Julian Moosmann\orcidlink{0009-0007-0283-0031}\textsuperscript{1},
Philipp Mayer\orcidlink{0000-0002-4554-7937}\textsuperscript{1},
Luca Benini\orcidlink{0000-0001-8068-3806}\textsuperscript{1,2},
Michele Magno\orcidlink{0000-0003-0368-8923}\textsuperscript{1}}
\IEEEauthorblockA{\textit{\textsuperscript{1} Department of Information Technology and Electrical Engineering, ETH Zurich}
\textit{8092 Zurich, Switzerland.}} 
\IEEEauthorblockA{\textit{\textsuperscript{2} Department of Electrical, Electronic and Information Engineering, University of Bologna},
\textit{40136 Bologna, Italy.}}
}

\maketitle

\begin{abstract}

Event cameras enable energy-efficient visual sensing, yet adapting event-based object detectors to new classes on resource-constrained microcontrollers remains challenging. This work evaluates class-incremental event-based object detection by combining frozen feature extraction with lightweight on-device training on NPU-equipped Arm Cortex-M55/M85 microcontrollers.

A 4.4 M-parameter recurrent vision transformer (RVT-T) is deployed using mixed INT8/INT16 quantization and compared with stateless YOLOv8n and YOLO26n on eTraM, an event-based traffic-monitoring dataset. Pseudo-label prediction-layer adaptation and class-specific detection heads (Cerberus) are evaluated using host-based detection accuracy and independently measured MCU execution costs.

Graph and precision optimizations reduce the Gen1 RVT-T tensor arena from \SI{7.66}{MiB} to \SI{4.73}{MiB} while preserving floating-point accuracy; five-window state initialization reduces feature-extraction time from approximately \SI{7}{h} to \SI{9}{min} with a 0.3-point decrease in base-model average precision at IoU 0.5 (AP$_{50}$). At a new-class AP$_{50}$ of 5, estimated learning costs are approximately \SI{2}{min} and less than \SI{20}{J} for stateless detectors with Cerberus, compared with a projected \SI{13}{min} and \SI{106}{J} for RVT-T.

\end{abstract}

\section{Introduction}
\label{sec:introduction}
Autonomous sensing platforms in \gls{iot} applications increasingly require visual understanding under stringent energy and communication constraints \cite{moosmann2026energy,gallego2020event}. Event-based cameras offer an energy-efficient sensing modality by asynchronously measuring scene changes \cite{gallego2020event} while local processing on low-power \glspl{mcu} reduces transmission energy \cite{moosmann2026energy,lin_mcunet_2020} and helps preserve data privacy \cite{Ravaglia2021LatentReplay,lin2022device}. 

Although object detection on \glspl{mcu} has been demonstrated using highly optimized frame-based networks \cite{lin_mcunet_2020,moosmann2023tinyissimoyolo,mcubench}, event-based architectures such as \gls{rvt} \cite{Gehrig_2023_CVPR} and \gls{sast} \cite{Peng_2024_CVPR} were developed for high-performance detection rather than \gls{mcu} deployment. Their attention mechanisms and recurrent states introduce additional computational and memory requirements. For instance, the 4.4 M-parameter \gls{rvt}-T requires at least \SI{4.2}{MiB} for its 8-bit weights alone\cite{Gehrig_2023_CVPR}.

\usetikzlibrary{decorations.pathreplacing}%
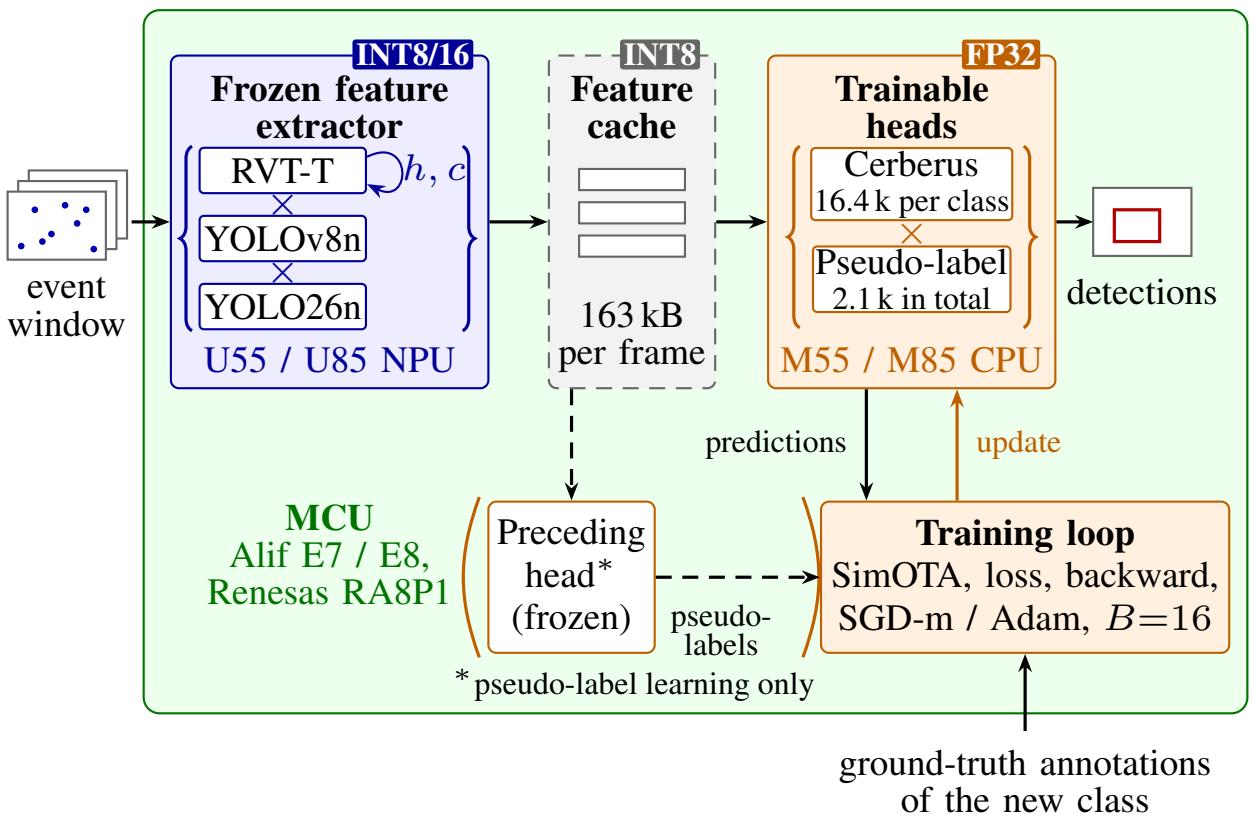
\begin{figure}[t]
  \centering
  \def\figsmall{\fontsize{6pt}{6.5pt}\selectfont}
  \begin{tikzpicture}[x=1mm, y=1mm, font=\scriptsize, >={Stealth[length=1.2mm]},
      blk/.style={draw, rounded corners=1.5pt, inner sep=0pt, minimum height=22mm, minimum width=#1},
      sub/.style={draw, rounded corners=1.5pt, align=center, inner sep=1pt, minimum height=10mm, minimum width=#1},
      chip/.style={draw=#1, fill=white, rounded corners=0.8pt, align=center, inner sep=0.5pt, minimum height=3.3mm},
      title/.style={align=center, font=\scriptsize\bfseries},
      lbl/.style={font=\figsmall},
      badge/.style={fill=#1, text=white, font=\figsmall\bfseries, inner sep=0.7pt, rounded corners=0.6pt},
      flow/.style={->, semithick},
      brace/.style={decorate, decoration={brace, amplitude=0.8mm}, semithick, draw=#1},
    ]
    \colorlet{npuc}{blue!60!black}
    \colorlet{mcuc}{orange!75!black}
    \colorlet{memc}{black!60}
    \colorlet{mcu}{green!45!black}

    \draw[rounded corners=3pt, fill=green!7, draw=mcu] (11.2, 14) rectangle (84.2, -32.5);
    \node[align=center, text=mcu] at (23.5, -22) {\textbf{MCU}\\[-1pt]Alif E7 / E8,\\[-1pt]Renesas RA8P1};

    \foreach \d in {1.4, 0.7, 0} \draw[fill=white, draw=black!60] (2.2+\d, -2.5+\d) rectangle ++(6.5, 4.5);
    \foreach \p/\c in {3.1/-1.6, 4.0/0.8, 5.1/-0.8, 6.0/1.1, 6.8/-0.1, 7.9/-1.8, 4.5/-1.3, 7.4/0.8}
      \fill[blue!70!black] (\p, \c) circle (0.22);
    \node[align=center] at (6.1, -5.6) {event\\[-1pt]window};

    \node[blk=21mm, fill=blue!7, draw=npuc] (ext) at (23.5, 0) {};
    \node[title] at (23.5, 7.6) {Frozen feature\\[-1pt]extractor};
    \node[chip=npuc, minimum width=11mm, minimum height=3mm] (rvt) at (20.4, 3.4) {RVT-T};
    \node[chip=npuc, minimum width=11mm, minimum height=3mm] at (20.4, -1.1) {YOLOv8n};
    \node[chip=npuc, minimum width=11mm, minimum height=3mm] at (20.4, -5.6) {YOLO26n};
    \foreach \y in {1.15, -3.35} \node[text=npuc] at (20.4, \y) {$\times$};
    \draw[brace=npuc] (14.4, -7.2) -- (14.4, 5.0);
    \draw[brace=npuc] (32.3, 5.0) -- (32.3, -7.2);
    \draw[->, npuc] ([yshift=0.9mm]rvt.east) .. controls +(3, 1.5) and +(3, -1.5) .. ([yshift=-0.9mm]rvt.east);
    \node[text=npuc] at (30.4, 3.4) {$h,c$};
    \node[text=npuc] at (23.5, -9.1) {U55 / U85 NPU};
    \node[badge=npuc, anchor=east] at ([xshift=-1mm]ext.north east) {INT8/16};

    \node[blk=11mm, fill=black!5, draw=memc, densely dashed] (cache) at (43.5, 0) {};
    \node[title] at (43.5, 7.6) {Feature\\[-1pt]cache};
    \foreach \y in {2.8, 0.6, -1.6} \draw[memc, fill=white] (40, \y-0.7) rectangle ++(7, 1.4);
    \node[align=center] at (43.5, -7.6) {163\,kB\\[-1pt]per frame};
    \node[badge=memc, anchor=east] at ([xshift=-1mm]cache.north east) {INT8};

    \node[blk=19mm, fill=orange!12, draw=mcuc] (heads) at (62, 0) {};
    \node[title] at (62, 7.6) {Trainable\\[-1pt]heads};
    \node[chip=mcuc, minimum width=13mm] (cerb) at (62, 2.5) {Cerberus\\[-1.5pt]{\figsmall 16.4\,k per class}};
    \node[chip=mcuc, minimum width=13mm, anchor=north] at ([yshift=-1.6mm]cerb.south)
      {Pseudo-label\\[-1.5pt]{\figsmall 2.1\,k in total}};
    \node[text=mcuc] at ([yshift=-0.8mm]cerb.south) {$\times$};
    \draw[brace=mcuc] (54.6, -7.0) -- (54.6, 5.0);
    \draw[brace=mcuc] (69.4, 5.0) -- (69.4, -7.0);
    \node[text=mcuc] at (62, -9.1) {M55 / M85 CPU};
    \node[badge=mcuc, anchor=east] at ([xshift=-1mm]heads.north east) {FP32};

    \draw[fill=white, draw=black!60] (74, -2.25) rectangle ++(6.5, 4.5);
    \draw[red!70!black, semithick] (75.4, -1.3) rectangle ++(3, 2.1);
    \node at (77.25, -4.6) {detections};

    \draw[flow] (10.4, 0) -- (ext.west);
    \draw[flow] (ext) -- (cache);
    \draw[flow] (cache) -- (heads);
    \draw[flow] (heads) -- (74, 0);

    \node[sub=11mm, fill=white, draw=mcuc] (prev) at (39.5, -23.5) {Preceding\\head$^{*}$\\(frozen)};
    \draw[mcuc, semithick] (33.4, -18.2) to[bend right=20] (33.4, -28.8);
    \draw[mcuc, semithick] (54.8, -18.2) to[bend left=20] (54.8, -28.8);
    \node[lbl] at (43.6, -30.6) {$^{*}$pseudo-label learning only};
    \node[sub=27mm, fill=orange!12, draw=mcuc] (train) at (69.5, -23.5)
      {\textbf{Training loop}\\SimOTA, loss, backward,\\SGD-m / Adam, $B{=}16$};
    \node[align=center] (gt) at (69.5, -37) {ground-truth annotations\\[-1pt]of the new class};

    \draw[flow, densely dashed] (prev.north |- cache.south) -- (prev);
    \draw[flow, densely dashed] (prev) -- node[pos=0.4, lbl, align=center, below=0.5mm] {pseudo-\\[-1pt]labels} (train);
    \draw[flow] (gt) -- (train);
    \draw[flow] ([xshift=-3mm]heads.south) -- node[lbl, left] {predictions} ([xshift=-3mm]train.north -| heads.south);
    \draw[flow, mcuc] ([xshift=3mm]train.north -| heads.south) -- node[lbl, right] {update} ([xshift=3mm]heads.south);
  \end{tikzpicture}
\caption{On-device class-incremental learning pipeline. Quantized features are extracted on the NPU and cached for training lightweight detection heads on the CPU. Only RVT-T maintains recurrent states between event windows.}
  \label{fig:system}
\end{figure}

This resource mismatch is further exacerbated by on-device \gls{cl}, which requires additional memory for gradients, optimizer states, and intermediate features to adapt to new classes while retaining previously acquired knowledge \cite{Ravaglia2021LatentReplay,Shalby2026Cerberus}. While \gls{od} learning refers to parameter updates executed on the target device, \gls{cl} addresses sequential adaptation to new classes without forgetting previously learned ones. Although on-device training within \SI{256}{kB} of \gls{sram} \cite{lin2022device} and optimized training libraries for parallel \glspl{mcu} \cite{Nadalini2022PULPTrainLib} have been demonstrated, these approaches predominantly target classification or compact networks rather than larger recurrent event-based detectors.

In this work, a unified evaluation protocol is established to systematically compare class-incremental adaptation strategies across recurrent and stateless event-based detectors. Furthermore, deployment performance and execution costs are independently characterized on \gls{npu}-enabled \glspl{mcu}, revealing the trade-offs between detection accuracy, computational cost, and hardware resource constraints.
 The key contributions of this work are:
\begin{enumerate*}[label=(\roman*),font=\itshape]
    \item \textbf{Class-incremental event-based object detection} is evaluated  on \glspl{mcu} through lightweight on-device learning.
    \item \textbf{Mixed-precision deployment of the 4.4 M-parameter \gls{rvt}-T} model is demonstrated on the \textsc{Alif E7/E8} and \textsc{Renesas RA8P1}, characterizing quantization, memory requirements, and the impact of \gls{npu} architecture on inference performance.
    \item \textbf{Accuracy and end-to-end on-device learning cost} are evaluated for recurrent \gls{rvt}-T and stateless YOLOv8n and YOLO26n using pseudo-label adaptation and class-specific heads (Cerberus).  With Cerberus, a new-class AP$_{50}$ of 5 is reached in \SI{2}{min} and under \SI{20}{J} by the stateless detectors, compared with \SI{13}{min} and \SI{106}{J} for \gls{rvt}-T with five-window warm-up, without forgetting previously learned classes.
\end{enumerate*}


\section{Related Work}
\label{sec:related_work}

\subsection{Object Detection on Microcontrollers}
Network optimization and efficient deployment frameworks have enabled object detection on \glspl{mcu}, as demonstrated by MCUNet \cite{lin_mcunet_2020}. TinyissimoYOLO demonstrated object detection with \SI{422}{k} parameters \cite{moosmann2023tinyissimoyolo}, while MCUBench evaluated over 100 YOLO detectors across seven \glspl{mcu} \cite{mcubench} and microYOLO demonstrated single-shot detection on Cortex-M devices \cite{microyolo}. Larger detectors have also been deployed on \gls{npu}-enabled \glspl{mcu} \cite{moosmann2026energy}. In contrast, event-based detection with architectures not optimized for \glspl{mcu} is demonstrated here.

\subsection{On-Device and Continual Learning on MCUs}
On-device learning on \glspl{mcu} has been enabled by memory- and compute-efficient training methods, including restricted gradient updates in TinyTL \cite{cai2020tinytl}, sparse training within \SI{256}{kB} of \gls{sram} \cite{lin2022device}, optimized backpropagation kernels in PULP-TrainLib \cite{Nadalini2022PULPTrainLib}, and resource-aware updates in TinyTrain \cite{Kwon2024TinyTrain}. While these methods reduce training requirements, the present work additionally considers the feature-extraction cost of larger event-based detectors.

For continual learning, quantized latent replay reduced memory requirements fourfold on PULP hardware \cite{Ravaglia2021LatentReplay}, while binary networks were investigated for keyword spotting \cite{Vu2025SAS}. More recently, pseudo-label adaptation for depth estimation was demonstrated on GAP9 \cite{Nadalini2026Depth}, and accelerator-aware fine-tuning of compact transformers was investigated using \textsc{TrainDeeploy} on a simulated RISC-V SoC \cite{traindeeploy2026}. In contrast, class-incremental event-based object detection is evaluated in this work using recurrent and stateless architectures with on-\gls{mcu} learning.

\subsection{Continual Learning for Object Detection}
Class-incremental object detection requires preserving both classification and localization of previously learned classes. Knowledge distillation was introduced for incremental object detection by Shmelkov et al. \cite{Shmelkov_2017_ICCV} and later extended to transformer-based detectors using within-class and between-class distillation \cite{Kang_2023_ICCV}. In contrast, the methods evaluated here avoid feature-level distillation to reduce on-device computational requirements.

Memory-efficient replay was demonstrated by \gls{abr}, which stores foreground objects instead of complete images \cite{Liu_2023_ICCV}. For edge deployment, RILOD introduced classification, localization, and feature distillation in edge-only and edge-cloud configurations \cite{Li2019RILOD}. Unlike these approaches, the proposed adaptation strategies require neither stored replay samples nor feature-level distillation.

Cerberus enabled class-incremental detection on \glspl{mcu} using class-specific heads for frame-based YOLO networks, while freezing the backbone and previously learned heads \cite{Shalby2026Cerberus}. In contrast, this work extends Cerberus to recurrent and stateless event-based detectors and compares it with pseudo-label adaptation \cite{wang2025psedet,Wu_2024_CVPR}, considering detection accuracy, forgetting, and the combined cost of feature extraction and parameter updates.

\begin{table}[t]
\centering
\label{tab:related_work}
\caption{Comparison of related work.}
\renewcommand{\arraystretch}{1.1}
\resizebox{\linewidth}{!}{%
\setlength{\tabcolsep}{8pt}
\begin{tabular}{lcccc}
\toprule
\textbf{Work (Venue/Year)} &
\textbf{\gls{mcu}} &
\textbf{Event} &
{\tiny\textbf{Detection}} &
\textbf{\gls{cl}} \\
\midrule
TinyissimoYOLO (AICAS'23) \cite{moosmann2023tinyissimoyolo}
    & \checkmark & -- & \checkmark & -- \\
Latent Replay (JETCAS'21) \cite{Ravaglia2021LatentReplay}
    & \checkmark & -- & -- & \checkmark \\
MCUBench (ECCVW'24) \cite{mcubench}
    & \checkmark & -- & \checkmark & -- \\
TrainDeeploy (DATE'26) \cite{traindeeploy2026}
    & \checkmark & -- & -- & \checkmark \\
Cerberus (JSEN'26) \cite{Shalby2026Cerberus}
    & \checkmark & -- & \checkmark & \checkmark \\
\gls{rvt} (CVPR'23) \cite{Gehrig_2023_CVPR}
    & -- & \checkmark & \checkmark & -- \\
\midrule
\textbf{This Work}
    & \checkmark & \checkmark & \checkmark & \checkmark \\
\bottomrule
\end{tabular}
}
\end{table}

\subsection{Event-Based Object Detection}
Event-based cameras provide asynchronous visual information with low sensing latency, high dynamic range, and reduced redundant data acquisition \cite{gallego2020event}. While event-based visual processing on \glspl{mcu} has been demonstrated for visual odometry through TinyDEVO \cite{Marchei_2026_CVPRW}, object detection relies on more complex architectures. \gls{rvt} introduced recurrent attention-based detection \cite{Gehrig_2023_CVPR}, while \gls{sast} proposed scene-adaptive sparse attention to reduce computational redundancy \cite{Peng_2024_CVPR}. In contrast, this work demonstrates the deployment of recurrent event-based object detection on resource-constrained \glspl{mcu}.

LEOD demonstrated label-efficient event-based detection through pseudo-label generation and offline self-training \cite{Wu_2024_CVPR}, while on-device learning from event data was demonstrated for monocular depth estimation on an embedded GPU \cite{Hagenaars_2025_CVPR}. In contrast, this work evaluates class-incremental event-based object detection with MCU-compatible training, considering both feature-extraction and parameter-update costs.

\section{Class-Incremental Learning Method}
\label{sec:implementation}
As illustrated in \cref{fig:system}, the proposed pipeline combines event representation and frozen feature extraction with feature caching and lightweight detection-head adaptation to enable class-incremental learning.

\subsection{Event Representation and Detection Networks}
All networks process non-overlapping \SI{50}{ms} event windows represented by 20-channel histograms of per-pixel event counts (ten temporal bins per polarity), with timestamps normalized between the first and last event. For eTraM \cite{etram}, the $1280\times720$ resolution is reduced by $4\times4$ sum pooling to $320\times180$, with counts clipped at 160 and zero-padding to $192\times320$. The same input representation is used for all backbones without additional normalization.

To compare recurrent and stateless feature extraction, three detectors are considered: \gls{rvt}-T \cite{Gehrig_2023_CVPR}, YOLOv8n and YOLO26n \cite{yolov26}. \gls{rvt}-T combines convolutional feature extraction with local and grid attention (MaxViT) and a convolutional \gls{lstm} in each of its four stages, allowing temporal information to propagate across event windows. The stages operate at strides 4, 8, 16, and 32, with the last three providing detection features. In contrast, the YOLO backbones process each window independently: YOLOv8n uses C2f convolutional blocks, while YOLO26n combines C3k2 blocks with a final C2PSA attention block. Both retain their native backbone architectures, with the first convolution adapted to 20 input channels.

To establish a controlled comparison, all three backbones use a common \gls{pafpn} design and YOLOX \cite{ge2021yolox} decoupled detection head, replacing the native YOLO necks and heads. The neck channels follow the backbone outputs, including a 128-channel stride-8 path for YOLO26n compared with 64 channels for the other models, while all detection heads use 64-channel stems and classification/regression towers. The resulting networks contain \SI{4.41}{M}, \SI{2.46}{M}, and \SI{2.76}{M} parameters, respectively, and are trained from scratch using identical base-class data, loss, and training schedules to avoid pretraining on subsequently introduced classes.

\subsection{Frozen Feature Extraction and Quantization Strategy}
To limit the computational and memory requirements of adaptation, the backbone, neck, stems, and classification/regression towers remain frozen, while learning is restricted to lightweight detection-head layers. Features are extracted once per selected training frame and reused across updates, avoiding repeated backbone execution. Host accuracy experiments cache neck outputs, whereas device training uses method-specific head features (see \cref{sec:methodology}).

For deployment, static post-training quantization is applied using per-channel INT8 weights and calibrated activation ranges. The YOLO networks predominantly use INT8 activations, retaining INT16 precision in early downsampling layers and applying activation-range clipping and bias correction. In contrast, full INT8 quantization of \gls{rvt}-T introduces substantial errors in recurrent states and normalization operations, requiring INT16 activations throughout most layers. INT8 is applied selectively to attention matrix-multiplication inputs, the stage-1 MLP, and inverse-square-root operations in later LayerNorms to reduce memory and accommodate supported operations. The first LayerNorm remains in FP32 because the large variance range of sparse event features causes numerical instability with integer quantization.

\subsection{Class-Incremental Adaptation and State Handling}
Two complementary learning approaches are evaluated. For pseudo-label adaptation, the existing prediction layers are extended to new classes, while old-class knowledge is retained through pseudo-labels generated by the preceding model \cite{wang2025psedet,Wu_2024_CVPR}. These predictions are generated once per learning phase and filtered at a score threshold of 0.5. Pseudo-boxes overlapping new-class annotations by an IoU of at least 0.5 are discarded, and the remaining boxes are combined with new-class ground truth. Only the final classification, regression, and objectness convolutions are updated, including old-class outputs, resulting in 2,145 trainable parameters for six classes and 2,535 for eight classes. Since these parameters are shared, old-class retention relies on pseudo-label supervision and forgetting remains possible.

Alternatively, Cerberus \cite{Shalby2026Cerberus} introduces independent classification/regression head pairs for each new class, comprising 16'407 parameters across three feature scales. The original base head and previously learned pairs remain frozen. Each classification branch applies two 3$\times$3 convolutions and a prediction convolution to the 64-channel stem features, while the regression branch uses a 1$\times$1 convolution on frozen regression-tower features. Each pair uses class-specific assignments, with losses summed for a joint update. Predictions from all heads are combined through class-wise non-maximum suppression. Since previous heads remain unchanged, old-class predictions are preserved without replay or distillation. Unlike the shared prediction layers, Cerberus uses its class score directly as objectness.

Both approaches use SimOTA \cite{ge2021yolox} assignment, IoU regression, and binary cross-entropy losses for classification and objectness, weighted as $(5L_{\mathrm{IoU}}+L_{\mathrm{obj}}+L_{\mathrm{cls}})/\max(N_{\mathrm{pos}},1)$. Training uses floating-point precision and batches of 16 samples. The cached features differ between methods: pseudo-label adaptation uses classification- and regression-tower outputs, whereas Cerberus uses stem and regression-tower outputs. For recurrent \gls{rvt}-T, preceding event windows are processed to initialize the state before each labeled frame. Full streaming propagates the state across a sequence, whereas five-window initialization ($W=5$) resets the state and processes five preceding windows before the labeled frame. Only the labeled frame's features are cached, without recurrent states.

\begin{table}[t]
\centering
\caption{eTraM deployment ($20\times192\times320$): base-class AP$_{50:95}$ and hardware performance.}
\label{tab:deployment}
\footnotesize
\setlength{\tabcolsep}{5pt}
\renewcommand{\arraystretch}{1.}
\resizebox{\linewidth}{!}{%
\begin{tabular}{@{}lccccccc@{}}
\toprule
& \textbf{Params} & \textbf{GMAC} &
\textbf{AP$_{50:95}$} &
\textbf{Arena} &
\multicolumn{3}{c}{\textbf{Latency (ms)}} \\
\cmidrule(l){6-8}
\textbf{Network} &
\textbf{(M)} & &
\textbf{FP32 $\rightarrow$ INT} &
\textbf{(MiB)} &
\textbf{E7} & \textbf{E8} & \textbf{RA8P1} \\
\addlinespace[1pt]
\multicolumn{5}{@{}l}{\textit{Arm CPU / MHz}}
    & M55/400 & M55/400 & M85/1000 \\
\multicolumn{5}{@{}l}{\textit{Ethos NPU / MHz}}
    & U55/400 & U85/400 & U55/500 \\
\multicolumn{5}{@{}l}{\textit{Main SRAM (MiB)}}
    & 6.5 & 8.0 & 1.625 \\
\midrule
\gls{rvt}-T
& 4.41 & 1.03 & 15.7 $\rightarrow$ 15.5
& 3.57 & 453.5 & 174.8 & 3508$^{a}$ \\
YOLOv8n
& 2.46 & 0.57 & 11.9 $\rightarrow$ 11.1
& 1.41 & 34.3 & 23.6 & 21.7 \\
YOLO26n
& 2.76 & 0.66 & 13.5 $\rightarrow$ 11.4
& 1.41 & 44.0 & 27.3 & 30.5 \\
YOLOv8s$^{b}$
& 9.81 & 2.18 & 25.2 $\rightarrow$ 14.5
& 1.65 & 109.1 & 80.5 & 323.5$^{a}$ \\
\bottomrule
\end{tabular}
}
\vspace{1pt}
{\scriptsize\raggedright
$^{a}$External \gls{sdram} arena (measured \SI{245}{MB/s});
$^{b}$Inference only.\par}
\end{table}

\section{Experimental Setup and Hardware Evaluation}
\label{sec:methodology}
\subsection{Dataset and Learning Protocol}
The evaluation is conducted on eTraM \cite{etram}, comprising eight object classes and 112 training, 25 validation, and 30 test sequences. Three sequential learning phases are defined, starting with car, truck, tram, and wheelchair, followed by pedestrian and bicycle, and finally bus and motorbike. Annotation budgets of $K\in\{100,500,\mathrm{all}\}$ frames per new class are evaluated using identical sample selections across architectures and methods. All three base networks are trained from scratch using AdamW, the same YOLOX loss, and a 150,000-update schedule. The base checkpoint initializes every method for the first increment; the second increment starts from the corresponding first-increment result. 
\subsection{Deployment Platforms, Toolchain, and Memory}

Inference latency is evaluated on three \gls{mcu} platforms: the \textsc{Alif DK-E7}, \textsc{Alif DK-E8}, and \textsc{Renesas EK-RA8P1}, whose processor and memory specifications are summarized in \cref{tab:deployment}. Full training and energy measurements are performed on the \textsc{Alif E7}, while the E8 and RA8P1 provide selected short training benchmarks. On the E7, two \gls{sram} regions are combined through address translation to provide \SI{6.5}{MiB} of contiguous activation memory, while quantized weights are read from external \gls{ospi} flash and training parameters reside in the \SI{1}{MiB} \gls{dtcm}.

The trained networks are converted from \textsc{PyTorch} through ONNX to \textsc{TensorFlow Lite}, followed by static post-training quantization and compilation using \textsc{Arm Vela}. Calibration uses 196 eTraM validation windows or 247 Gen1 training windows, with additional activation-range clipping and bias correction for YOLO. Most feature-extraction operations are executed on the NPU, while the first LayerNorm of \gls{rvt}-T remains in FP32 on the \gls{cpu}. Both learning approaches are implemented using a custom C training library, accelerated through \textsc{CMSIS-DSP} and Arm Helium instructions.

On-device training uses an \SI{832}{KiB} \gls{dtcm} buffer for parameters, gradients, optimizer states, and intermediate activations. The calculated requirements are \SI{760}{KiB} for two Cerberus head pairs and \SI{274}{KiB} for pseudo-label adaptation, compared with \SI{5.6}{MB} for the complete detection head. Batches are processed sample by sample with gradient accumulation, avoiding a batch-sized activation buffer. For device training, method-specific INT8 head features (\SI{163}{kB} per labeled frame) and pseudo-labels are generated on the host and preloaded into external \gls{ospi} flash; runtime cache writes and pseudo-label generation are not implemented on the MCU.

\subsection{Detection Accuracy and Continual-Learning Evaluation}
Detection performance is evaluated using COCO AP$_{50:95}$ and AP50, separately reported for previously learned ($AP_{\mathrm{old}}$), newly introduced ($AP_{\mathrm{new}}$), and all evaluated classes ($AP_{\mathrm{all}}$). Forgetting is quantified as the decrease in old-class accuracy relative to the preceding learning phase. Tram and wheelchair are excluded from aggregated incremental-learning metrics because they are underrepresented in the test set.

Quantization accuracy is evaluated against the floating-point models on the complete eTraM test set. Additionally, Gen1 \cite{de2020large} is used to verify the \gls{rvt}-T quantization independently at its established $256\times320$ input resolution.

Continual learning performance is evaluated for 50, 100, 250, 500, 1000, and 2000 training updates, comparing Cerberus and pseudo-label prediction-layer adaptation on all three backbones. Naive fine-tuning---updating the complete detection head using only new-class labels--- and joint end-to-end training (Oracle-E2E) are included as reference approaches. Each training budget is evaluated independently, allowing the achieved detection accuracy to be compared against the corresponding on-device learning cost.

\subsection{Hardware Performance and Learning Cost}

 Latency is determined using \gls{cpu} cycle counters and NPU performance counters, averaged over 20 executions. Energy is measured on the E7's \SI{3.3}{V} SoC supply using a \textsc{Nordic PPK2} at \SI{100}{kS/s}. Tensor-arena sizes are obtained from compilation, while training-buffer requirements are calculated from the static allocator layout.

The total learning cost combines separately measured MCU execution times for feature extraction and training updates, including input copies, cache-slot writes, and modeled pseudo-label processing. Each update includes dequantization, head inference, assignment, loss computation, backpropagation, and optimizer execution. Host-to-board transfer, event-histogram generation, and accuracy evaluation are excluded; an integrated extraction--cache--training run was not performed. 
Where direct measurements are unavailable, costs from comparable heads are used as proxies: \gls{rvt}-T Cerberus uses YOLO26n measurements, while YOLOv8n Cerberus uses an SGD benchmark despite Adam training.

\section{Results and Discussion}
\label{sec:results}
\subsection{Quantization and Deployment Performance}
The mixed-precision quantization procedure preserves the \gls{rvt}-T detection accuracy on the Gen1 dataset, achieving \SI{38.23}{AP_{50:95}} compared with \SI{38.22}{AP_{50:95}} in floating-point precision, whereas full INT8 quantization reduces AP$_{50:95}$ to 18.4. eTraM achieves similar accuracy preservation, with the deployed \gls{rvt}-T reaching \SI{15.5}{AP_{50:95}}, as summarized in \cref{tab:deployment}. 

For the Gen1 benchmark \cite{de2020large} ($256\times320$), restructuring the initial convolution and reordering \gls{lstm} operations reduce the \gls{rvt}-T tensor arena from \SI{7.66}{MiB} to \SI{5.24}{MiB} without changing numerical computations. Quantizing the stage-1 MLP activations to INT8 further reduces the arena to \SI{4.73}{MiB} while preserving detection accuracy. Due to the smaller input resolution ($192\times320$), the corresponding tensor arena for eTraM requires only \SI{3.57}{MiB}. 

\subsection{Inference Latency, Energy, and Platform Effects}
Despite comparable model sizes, execution latency differs substantially. \gls{rvt}-T requires \SI{453.5}{ms} per event window, compared with \SI{34.3}{ms} and \SI{44.0}{ms} for YOLOv8n and YOLO26n, respectively, on \textsc{Alif E7}. 
In \gls{rvt}-T, attention matrix multiplication accounts for \SI{38}{\%} of \textsc{Ethos-U55} execution time despite contributing only \SI{0.7}{\%} of \glspl{mac}, highlighting a bottleneck alleviated by the \textsc{Ethos-U85} in the E8.

Despite requiring approximately twice the operations of \gls{rvt}-T, YOLOv8s achieves a measured inference latency of \SI{109.1}{ms}, corresponding to a 4.2-fold speedup. Furthermore, an energy consumption of only \SI{15.2}{mJ} per inference is measured, compared with \SI{69.2}{mJ} for \gls{rvt}-T, corresponding to a 4.6-fold reduction.

The comparison across \gls{mcu} platforms further highlights the influence of hardware acceleration and memory architecture. On the E8, \gls{rvt}-T inference is accelerated by \SI{2.6}{\times} through the improved transformer execution capabilities of the \textsc{Ethos-U85}, reaching \SI{174.8}{ms}. 
On the RA8P1 (\SI{1.83}{MiB} total \gls{sram}), the \gls{rvt}-T and YOLOv8s arenas use external 32-bit \gls{sdram} (\SI{125}{MHz}, measured \SI{245}{MB/s}), increasing latency to \SI{3.5}{s} and \SI{323.5}{ms}, respectively. Furthermore, the RA8P1 provides only \SI{128}{KiB} of \gls{dtcm}, requiring the training buffers to be allocated in \gls{sram}. 
Consequently, a Cerberus update takes \SI{1.931}{s} on the RA8P1 versus \SI{1.948}{s} on the E7, despite its 2.5-fold \gls{cpu}-clock advantage. These results show that memory architecture, combined with computational performance, determines the efficiency of both inference and on-device learning.

\begin{table}[t]
\centering
\caption{Class-incremental AP$_{50}$ (\%) on eTraM ($K=100$; 2000 updates).}
\label{tab:cl}
\footnotesize
\setlength{\tabcolsep}{7pt}
\renewcommand{\arraystretch}{0.9}
\begin{tabular}{@{}clccccc@{}}
\toprule
& & \multicolumn{3}{c}{+ Pedestrian, bicycle}
    & \multicolumn{2}{c}{+ Bus, motorbike} \\
\cmidrule(lr){3-5}
\cmidrule(l){6-7}
& Method & Old & New & $F$ & New & $F$ \\
\midrule
\multirow{4}{*}{\rotatebox[origin=c]{90}{RVT-T}}
& Naive          & 10.1 & 13.1\,{\scriptsize$\pm$0.3} & 34.8 & 5.0 & 10.6 \\
& Cerberus$^{a}$ & 44.9 & 6.6\,{\scriptsize$\pm$0.9} & 0.0 & 4.2 & 0.0 \\
& PL preds$^{a}$ & 45.4 & 3.0\,{\scriptsize$\pm$0.1} & $-0.5$ & 4.0 & 2.2 \\
& Oracle-E2E$^{b}$ & 44.7 & 53.2 & -- & 25.6 & -- \\
\midrule
\multirow{4}{*}{\rotatebox[origin=c]{90}{YOLOv8n}}
& Naive          & 0.5 & 10.6\,{\scriptsize$\pm$1.0} & 41.2 & 2.7 & 5.1 \\
& Cerberus$^{a}$ & 41.8 & 8.8\,{\scriptsize$\pm$0.9} & 0.0 & 3.5 & 0.0 \\
& PL preds$^{a}$ & 42.0 & 3.4\,{\scriptsize$\pm$0.2} & $-0.3$ & 2.7 & 1.5 \\
& Oracle-E2E$^{b}$ & 44.5 & 44.5 & -- & 19.9 & -- \\
\midrule
\multirow{4}{*}{\rotatebox[origin=c]{90}{YOLO26n}}
& Naive          & 11.7 & 14.2\,{\scriptsize$\pm$1.1} & 29.0 & 3.6 & 4.9 \\
& Cerberus$^{a}$ & 40.8 & 6.0\,{\scriptsize$\pm$0.4} & 0.0 & 3.6 & 0.0 \\
& PL preds$^{a}$ & 40.7 & 4.2\,{\scriptsize$\pm$0.7} & 0.0 & 4.8 & 2.0 \\
& Oracle-E2E$^{b}$ & 46.0 & 46.0 & -- & 19.2 & -- \\
\bottomrule
\end{tabular}
\vspace{1pt}
{\raggedright\scriptsize $^{a}$\gls{mcu}-compatible training;
$^{b}$Joint-training reference.\par}
\end{table}


\subsection{Class-Incremental Detection Performance}
The class-incremental results are summarized in \cref{tab:cl}. For $K=100$, Cerberus preserves old-class accuracy ($F=0$) across all three backbones, achieving new-class AP$_{50}$ of 6.6, 8.8, and 6.0 for \gls{rvt}-T, YOLOv8n, and YOLO26n, respectively. Compared with pseudo-label prediction-layer adaptation, new-class accuracy is improved by a factor of 1.4--2.6.

In contrast, naive fine-tuning achieves higher new-class accuracy after adding pedestrian and bicycle but introduces substantial forgetting, reducing old-class performance by 29 to \SI{41}{AP_{50}} points. When bus and motorbike are subsequently introduced, Cerberus continues to preserve the previously learned classes on all three architectures. However, new-class AP$_{50}$ remains low (3.5--4.2), and Cerberus does not consistently outperform prediction-layer adaptation after bus and motorbike are introduced.

With all available labels ($K=\mathrm{all}$), new-class AP$_{50}$ increases to 15.5, 17.5, and 11.1 with Cerberus for \gls{rvt}-T, YOLOv8n, and YOLO26n, respectively, whereas pseudo-label adaptation improves by only 0.2--0.3 AP$_{50}$ points. This suggests that adaptation is limited by the 2'145 trainable prediction-layer parameters, compared with 16'407 parameters per new class in Cerberus.

The MCU training implementation is verified against \textsc{PyTorch} on the full eight-class eTraM test set. AP$_{50:95}$ (MCU/PyTorch) values of 7.62/7.64 for YOLO26n with Cerberus and 7.73/7.74 for \gls{rvt}-T with pseudo-labels are obtained.

\subsection{Total On-Device Learning Cost}
Although faster updates are achieved with smaller prediction layers---\SI{322}{ms} for pseudo-labels versus \SI{1.95}{s} for Cerberus---, their lower new-class accuracy limits its advantage. For recurrent \gls{rvt}-T, feature extraction further increases the total learning cost.
While the stateless YOLO detectors process each labeled frame independently, \gls{rvt}-T must process preceding event windows to maintain its recurrent state. For $K=100$, full state propagation requires approximately \SI{7}{h} of NPU-graph processing (55,789 windows on average). Restricting initialization to five preceding windows reduces this to approximately \SI{9}{min}, with a measured decrease of 0.3 AP$_{50}$ points (44.9 to 44.6) for the base model before adaptation.

\begin{figure}[t]
    \centering
    \includegraphics[width=\columnwidth]{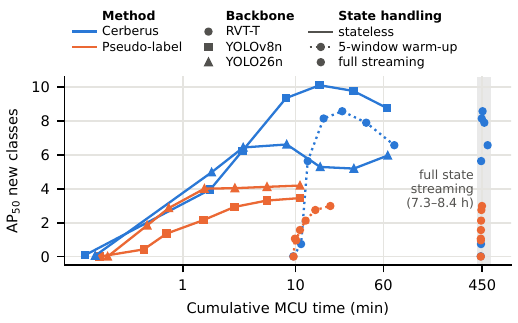}
    \caption{New-class AP$_{50}$ versus cumulative \gls{mcu} time on E7 ($K=100$, pedestrian/bicycle increment). Markers denote independent update budgets; \gls{rvt}-T uses full streaming or five-window warm-up ($W=5$).}
    \label{fig:learning_speed}
\end{figure}

The resulting learning efficiency is illustrated in \cref{fig:learning_speed}, where host-measured new-class accuracy is evaluated against accumulated MCU execution cost. At AP$_{50,\mathrm{new}}=5$, the estimated Cerberus costs are approximately \SI{2}{min} and less than \SI{20}{J} for either YOLO backbone, compared with a projected \SI{13}{min} and \SI{106}{J} for \gls{rvt}-T ($W=5$). Since Cerberus was not trained with five-window features, this projection combines measured warm-up costs with full-stream learning accuracy and may therefore be optimistic. For comparison, five-window pseudo-label training reduced new-class AP$_{50}$ by 0.3--0.8 points.

On the E7, the measured energy consumption is \SI{69.2}{mJ} per \gls{rvt}-T inference, \SI{51.3}{mJ} per prediction-layer update (\SI{402.8}{ms} benchmark), and \SIrange{243.6}{246.6}{mJ} per Cerberus update.

\section{Conclusion}
\label{sec:conclusion}
The 4.4 M-parameter \gls{rvt}-T, originally developed for high-performance event-based detection rather than \glspl{mcu}, was successfully deployed on Arm Cortex-M55/M85 processors with Ethos-U55/U85 acceleration, achieving \SI{174.8}{ms} inference latency on the \textsc{Alif E8}. Mixed INT8/INT16 quantization preserved Gen1 detection accuracy (38.22 FP32 vs. 38.23 quantized AP$_{50:95}$) within a \SI{4.73}{MiB} inference tensor arena. Class-incremental on-device learning was demonstrated using pseudo-label adaptation and Cerberus class-specific heads. At a new-class AP$_{50}$ of 5, the estimated learning costs for stateless YOLOv8n and YOLO26n with Cerberus are approximately \SI{2}{min} and less than \SI{20}{J}, compared with a projected \SI{13}{min} and \SI{106}{J} for \gls{rvt}-T with five-window warm-up, without forgetting previously learned classes.

These results highlight the importance of considering both feature-extraction cost and adaptation capacity when evaluating class-incremental learning on resource-constrained \glspl{mcu}.

\section*{Acknowledgment}
This research was funded by armasuisse Science \& Technology. Claude (Anthropic) and ChatGPT (OpenAI) assisted with manuscript drafting, editing, and code development. All AI-assisted content was verified by the authors, who assume full responsibility.

\bibliographystyle{IEEEtran}
\bibliography{ieee_bib}

\end{document}